\documentclass[10pt,conference]{IEEEtran}

\usepackage{cite}
\usepackage{amsmath}
\usepackage{graphicx}
\usepackage{booktabs}
\usepackage{tabularx}
\usepackage{xcolor}
\usepackage{url}
\usepackage{hyperref}

\usepackage{enumitem}
\usepackage[utf8]{inputenc}
\usepackage{textcomp}
\definecolor{heatmaplight}{HTML}{DBEAFE}
\definecolor{heatmapdark}{HTML}{1F4E79}
\usepackage{multirow}
\usepackage{tcolorbox}
\usepackage{tikz}
\usetikzlibrary{arrows.meta,positioning}

\begin{document}
\bstctlcite{IEEEexample:BSTcontrol}

\title{The Code-Freeze Rush in Kubernetes}

\author{
\IEEEauthorblockN{Elijah Adejumo}
\IEEEauthorblockA{\textit{George Mason University}\\
eadejumo@gmu.edu}
\and
\IEEEauthorblockN{Matteo Vaccargiu}
\IEEEauthorblockA{\textit{University of Hohenheim}\\
matteo.vaccargiu@uni-hohenheim.de}
\and
\IEEEauthorblockN{Brittany Johnson}
\IEEEauthorblockA{\textit{George Mason University}\\
johnsonb@gmu.edu}
}

\maketitle

\begin{abstract}
Kubernetes, which has become critical cloud infrastructure, ships three releases a year on a fixed calendar. Before each release, a code freeze stops new work, and the weeks until the release are used to test and stabilize the code. The deadline triggers a rush, as contributors try to merge their code in time for the coming release. Code merged late also reaches users sooner after merging, so it has less time to be tested before release. Late code can therefore show more problems after release even if it is no worse than code merged earlier. We separate these two explanations with a causal design on 25,579 merged pull requests across 27 Kubernetes releases. We find that (i) on each of the last 2 days before the freeze, 3 to 4 times as many pull requests become ready to merge as on an ordinary day, and the rush moves when the deadline moves; (ii) pull requests ready in the final week are more than twice as likely as earlier ones to have a problem found after release; (iii) four common explanations, namely the kind of changes that land late, pressure on review, a crowded merge queue, and the freeze itself, account for little of this gap; and (iv) in an exploratory analysis that follows every pull request for the same 180 days from merge, we detect no difference in problems in total, but more of late code's problems are found after release, as its shorter time between merge and release, which we call soak time, predicts. Release teams could therefore target how long late code runs before release, and studies that count defects after release can measure every change over the same window from its merge.
\end{abstract}

\begin{IEEEkeywords}
Release engineering, code freeze, causal inference, software defects, Kubernetes, mining software repositories
\end{IEEEkeywords}

\section{Introduction}

In recent years, large open-source projects have moved to time-based releases, shipping on a fixed calendar rather than whenever features are ready~\cite{7057555}. Kubernetes, the container orchestration system, has shipped three minor releases a year since 2021~\cite{kep2572}. Each release has a code freeze: every enhancement for the release, a new feature or change tracked by the release team, must be approved by a fixed date, after which only changes approved for the release are merged, for every pull request, until the freeze lifts; the release ships about four weeks after the freeze begins~\cite{k8sphases,k8scycle}. This fixed deadline invites a rush. The natural reading is that rushed code is worse, and this is not new to software engineering. Changes committed on Fridays~\cite{sliwerski2005fridays} or late at night~\cite{10.1145/1985441.1985464} were found to induce fixes more often, and time pressure has been linked to lower quality and skipped quality assurance~\cite{KUUTILA2020106257}.

These studies ask whether the timing of a change affects how often it fails. A separate question is whether timing affects when failures appear. At the release level, when Firefox moved to faster release cycles, users experienced no more post-release bugs, and bugs were fixed faster~\cite{6224279}. For a single change, the time between merge and release may matter in a similar way. Kubernetes treats this time as a period of testing and stabilization~\cite{k8scycle}, and the weeks before release focus on ``fixing bugs, eliminating test flakes and general release stabilization''~\cite{k8sphases}. Code merged late spends less of this time on the master branch before it reaches users. We therefore ask whether becoming ready to merge late moves a failure from before the release to after it. In causal terms, becoming ready late (the treatment) shortens the time from merge until release, a mediator, that is, a step between the treatment and the outcome. A shorter time could make a problem after release (the outcome) more likely even if the code is no worse (Section~\ref{sec:causal}).
 
Using 25,579 pull requests across 27 Kubernetes releases (v1.11--v1.37), where a \textit{problem} is a later revert or fix of a pull request, we answer 2 research questions:
\begin{description}
    \item[\textbf{RQ1}] \textit{How does the code-freeze rush unfold? }
     \item[\textbf{RQ2}] \textit{Does late code fail more often, or are its failures found later? }
     \end{description}

We find that the rush is concentrated in the final 48 hours before the freeze, moves when the deadline moves, and has grown since 2021.
The share of pull requests with a problem after release rises steadily as the freeze approaches, and \textit{late} pull requests, those ready to merge in the final week, are more than twice as likely as earlier ones to have one (\textbf{RQ1}). 

Late pull requests are larger and more heavily reviewed. Yet what lands late explains about 1\% of their higher rate of problems after release, pressure on review about 5\%, and a crowded merge queue and the freeze itself fail our tests (\textbf{RQ2}). Followed for the same 180 days after merge and adjusted for what lands late, late code shows no detectable difference in problems in total. More of late code's problems, however, are found after release, which matches its shorter soak time, the time between merge and release (\textbf{RQ2}).

\section{Background \& Related Work}

\textbf{The Kubernetes release cycle.} A pull request to Kubernetes merges only after a reviewer applies the \texttt{lgtm} (``looks good to me'') label and an approver applies the \texttt{approved} label; a merge bot then merges labeled pull requests once their tests pass. Before code freeze, every enhancement for the release must carry both labels, and because merges wait in a queue, approved pull requests may merge shortly after the deadline~\cite{k8sphases}. After the freeze, the release team accepts late enhancements only as exceptions, which should be ``well-tested'' and low risk~\cite{k8sphases}. The project describes its release process as ending in a \emph{stabilization} phase, and the roughly two weeks between the end of code freeze and the release are for resolving ``all remaining critical issues''~\cite{k8scycle}. Release engineering research has long argued that such processes shape software quality~\cite{7476775}. Development is organized in special interest groups (SIGs) that own areas of the code base; contributors interact far more often within an area than across areas, and issues that span several areas take longer to resolve~\cite{10.1145/3793302.3793342}.

\textbf{Timing and defects.} Śliwerski et al. found that changes committed on Fridays were more likely to induce fixes~\cite{sliwerski2005fridays}, and Eyolfson et al. found that commits made late at night were buggier~\cite{10.1145/1985441.1985464}. Time pressure more broadly has been linked to lower quality and skipped quality assurance~\cite{KUUTILA2020106257}. At the level of releases, Khomh et al. found that after Firefox moved to rapid releases, users experienced no more post-release bugs and bugs were fixed faster~\cite{6224279}, and Mäntylä et al. showed that shorter release cycles change how much and what kind of testing happens before release~\cite{10.1007/s10664-014-9338-4}.

\textbf{Measuring problems.} Defect studies often link a fix back to the change that introduced it~\cite{10.1145/1082983.1083147}, an approach whose links are known to be noisy~\cite{7588121,9402150}, and many count the defects found in a window after release~\cite{4273265}. The time between a change and the fix of a defect it introduced varies widely~\cite{10.1145/1137983.1138027}. Reverts are a second signal: a revert removes a change, often but not always because it broke something~\cite{7816476}. Review coverage and participation have been related to such post-release defects~\cite{10.1145/2597073.2597076}.

\textbf{Causal methods in software engineering.} Causal inference is increasingly used in software engineering~\cite{SIEBERT2023107198}. Furia et al.\ show that a causal analysis of the same data can reach different conclusions than an associational one~\cite{10.1145/3611667}, and a recent roadmap calls for counterfactual analyses with explicit assumptions and placebo checks~\cite{10.1145/3803437.3805585}. Propensity score weighting has estimated the effect of minor contributors on defects in Kubernetes configuration scripts~\cite{10.1145/3696630.3731618} and of AI-generated pull request descriptions on review time~\cite{10.1145/3643773}; both estimate one total effect and adjust only for measured confounders. Agarwal et al.\ show that trends mined from pull requests can reverse under equally defensible analysis choices, and call for naming the mediators through which an effect acts~\cite{agarwal20263100opinionscodereview}. We add an outcome model and author comparisons to the weighting, and split the total effect into two paths through a mediator, soak time.

\section{Methodology}

\subsection{Dataset Selection}
We collect every pull request merged into \texttt{kubernetes/kubernetes} across 27 releases (v1.11 to v1.37), whose code freezes fall between June 2018 and July 2026. For each release, we take the date and time of its code freeze and the date of its release from the release team's published schedule~\cite{k8sschedules}. The merge queue can delay a merge past the deadline, so we date each pull request by when it becomes \textbf{ready}, not when it merges. A pull request becomes ready when it has both the \texttt{lgtm} and \texttt{approved} labels. We rebuild each label history from the pull request's timeline and check it against the pull request's current labels.
We keep pull requests that become ready within 12 weeks before a code freeze, assign each to that release, and exclude those opened by bots.
Pull requests ready in the final 7 days are \textbf{late}, and those ready 2 to 12 weeks before the freeze are \textbf{early}.

This gives 25,579 pull requests, 4,035 of them late.

\subsection{Identifying Problems}
\label{sec:problems}
A pull request has a \textbf{problem} when a later pull request reverts or fixes it. We use the term ``problem'' because a revert shows that a change was pulled out, not always that it was faulty.

\textbf{Reverts:} We take as reverts the pull requests whose title starts with ``Revert'' or whose branch was created by GitHub's revert button.
We then link each revert to the pull request it undoes, using any one of three clues: the original's pull request number in the revert's title, branch name or description; the original's title quoted in the revert's title; or the commit recorded by \texttt{git revert}. We then check whether each revert undoes the original: whether it changes at least one of the original's files with the additions and deletions swapped.
 
\textbf{Fixes:} 
To find fixes, we first look for later pull requests labeled as a bug, regression, failing test or flake that reference the original pull request by its number. Pull requests reference each other for many reasons, so we then check whether the later pull request uses words such as ``regression'', ``broke'', or ``introduced in'', and whether it changes at least one file the original changed. 
One author then reviews every remaining pair inside the windows in which we measure problems (Sections~\ref{sec:rq1m} and~\ref{sec:rq2m}) and decides whether the later pull request is a fix.
The author sees the pairs in random order, with both pull requests' titles, descriptions, labels, and changed files, but not their dates or whether the original was late. Only pairs the author confirms count as fixes; undecided pairs are left out.

We report outcomes with two sets of links. \emph{All links}, which are all reverts and fixes found by the first step above, before any check. \emph{Checked links} keep only the reverts that pass the check and the fixes that pass both checks and that the author confirmed.

\subsection{Causal Question and Assumptions}
\label{sec:causal}

\begin{figure}[t]
\centering
\begin{tikzpicture}[every node/.style={font=\footnotesize, align=center},
  box/.style={draw, rounded corners, minimum height=0.6cm, inner sep=3pt},
  arr/.style={-{Stealth[length=2mm]}}]
\node[box] (c) at (0,1.75) {Composition: size, kind,\\SIGs, author};
\node[box] (t) at (0,0) {Ready late\\(final week)};
\node[box] (d) at (2.75,0.85) {Problems in\\the code};
\node[box] (m) at (2.75,-0.85) {Soak time};
\node[box] (y) at (5.4,0) {Problem found\\after release};
\draw[arr] (c) -- (t);
\draw[arr] (c) -- (d);
\draw[arr] (t) -- node[above, sloped, font=\scriptsize] {code path} (d);
\draw[arr] (t) -- node[below, sloped, font=\scriptsize] {soak path} (m);
\draw[arr] (d) -- (y);
\draw[arr] (m) -- (y);
\end{tikzpicture}
\caption{Assumed causal structure. Late readiness can raise problems found after release through the code (code path) or through a shorter soak time, the time between merge and release (soak path). Composition confounds the code path. Pressure on review, a crowded merge queue, and the freeze response are candidate mechanisms of the code path.}
\label{fig:dag}
\end{figure}
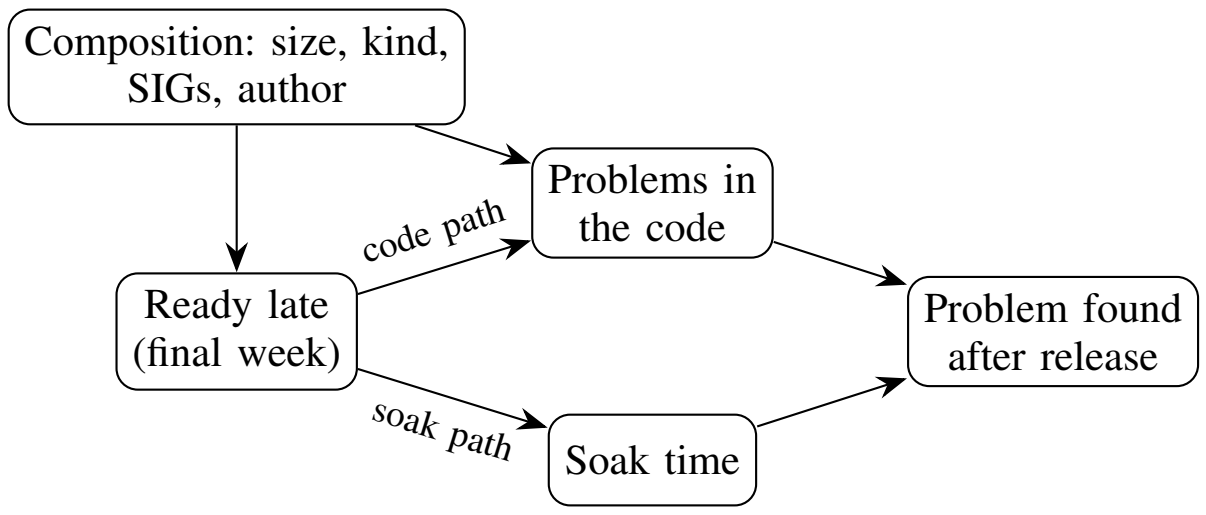

We want to know whether a pull request becoming ready late causes more problems after release, and through which path. Figure~\ref{fig:dag} shows the causal structure we assume. The \textit{treatment} is becoming ready late, in the final week before the freeze. The comparison group is early pull requests, ready 2 to 12 weeks before it. The \textit{outcome} is a problem found after release.

Late readiness can lead to this outcome in 2 ways. On the \textit{code path}, late code is worse: it contains more problems, so more problems are found after release. On the \textit{soak path}, late code is no worse, but it reaches users sooner after it merges, so a problem it contains has less time to be found before release. The 2 paths predict different results. If the code path holds, late pull requests have more problems in total. If only the soak path holds, they have as many problems as early ones, but more of them are found after release.

Late changes may also differ from early ones, for example in size, and larger changes are more likely to introduce defects~\cite{6341763}. Such differences in composition, such as size, kind, and author, affect both when a change becomes ready and how many problems it has. Composition is therefore a \textit{confounder} of the code path, a factor that affects both the treatment and the outcome, and we adjust for it. If the deadline instead shapes composition, composition lies on the code path; as reweighting changes the gap by only about 1\%, our conclusions hold either way.

We estimate 3 quantities. We define the effect of the treatment as the difference between what would happen to the same pull request if it were late and if it were early~\cite{10.1145/3803437.3804898}. For RQ1, we estimate the risk ratio, how many times as likely a late pull request is as an early one to have a problem found after release; we call the difference between late and early pull requests the \textit{gap}. The risk ratio includes both paths. For RQ2, we estimate (i) the difference in problems in total within 180 days of merge after adjusting for composition, which measures the code path, and (ii) the share of late pull requests' problems found after release that soak time alone predicts, which measures the soak path. We estimate (i) with inverse-probability weights: a logistic regression on the composition variables (Section~\ref{sec:rq2m}) gives each pull request's chance of being late $p$ (clipped to $[0.01, 0.99]$), and each early pull request gets weight $p/(1-p)$, so that early pull requests match late ones in composition and we estimate the effect on late pull requests. We combine the weights with a doubly robust estimator~\cite{10.1111/j.1541-0420.2005.00377.x}, which compares weighted residuals from a linear outcome model fitted on early pull requests and stays consistent if either the weights or the outcome model is correct.

These estimates are causal under 4 assumptions. First, given the composition variables, whether a pull request becomes ready late does not depend on the problems it would have; comparing pull requests by the same author also holds fixed what an author brings to every pull request. Second, for every late pull request, comparable early ones exist (overlap); we check this by confirming that the estimated chance of being late spans nearly the same range in both groups (0.01 to 0.93 for late pull requests, 0.01 to 0.89 for early ones) and that, after reweighting, every composition variable differs between the groups by less than 0.04 standard deviations. Third, the problems of one pull request do not depend on when others merge; a crowded merge queue would break this assumption~\cite{10.1214/16-AOAS1005}, so we test it as one of the explanations. Fourth, for the soak path, problems in late and early code take equally long to be found after merge, which we check by comparing their discovery times, the days from merge to the first problem (Section~\ref{sec:rq2res}). As a falsification test~\cite{10.1145/3803437.3805585}, a placebo, a fake deadline 6 weeks before the freeze, should show no gap (week 7 vs the other weeks 2--12).

\begin{figure*}[t]
\centering
\includegraphics[width=0.75\textwidth]{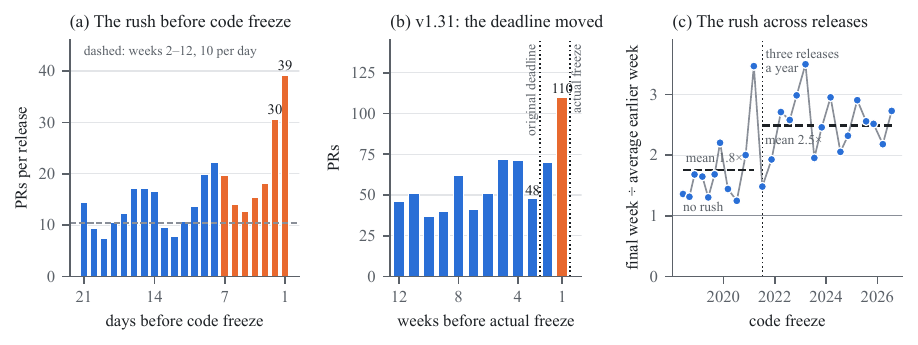}
\caption{The code-freeze rush in Kubernetes. (a) Pull requests per release by the day they became ready to merge, over the final three weeks before code freeze (27 releases, v1.11--v1.37); orange marks the final week. (b) v1.31 pull requests by week: the freeze was moved two weeks later, from the original deadline to the actual freeze. (c) Pull requests in each release's final week, divided by an average earlier week.}
\label{fig:rush}
\end{figure*}

\subsection{\textbf{How does the code-freeze rush unfold? (RQ1)}}
\label{sec:rq1m}

\textbf{The rush:} For each release, we count the pull requests that became ready on each day. We then compare the last days before the freeze begins with an ordinary day 2 to 12 weeks earlier. To measure the size of the rush in each release, we divide the number of pull requests in the final week by the number in an ordinary earlier week. We also ask whether the rush grew when Kubernetes moved to three releases a year (v1.22). We compare the share of late pull requests before and after this move with a regression weighted by release size, which also accounts for how far into the cycle the freeze fell. Finally, we examine release v1.31, where the freeze date was moved two weeks later~\cite{k8s131freeze}. We compare the week before the original deadline with the week before the new one.

\textbf{The impact:} We place each pull request in a group by how long before the freeze it became ready: 9--12 weeks, 5--8 weeks, 3--4 weeks, week 2, days 3--7, or the final 48 hours. Our main outcome is whether a pull request had a problem found in the 90 days after its release. Because every pull request in a release ships on the same day, this window covers the same dates for all of them. This window was still open for v1.37 when we collected the data (October 2026), so this outcome uses the 24,633 pull requests of v1.11--v1.36. We also count two outcomes measured from merge: a revert within 30 days, and a fix within 30 days. To compare late and early pull requests, we use the risk ratio (Section~\ref{sec:causal}). Pull requests in the same release share its release date and conditions, so our confidence intervals allow for this (clustered by release). We also run the placebo deadline (Section~\ref{sec:causal}).

\textbf{What changes as the freeze nears:} For the same six groups, we describe size (lines changed), kind (share labeled as features), review threads, author experience (prior pull requests), and days from merge to release.

\begin{figure*}[t]
\centering
\includegraphics[width=0.75\textwidth]{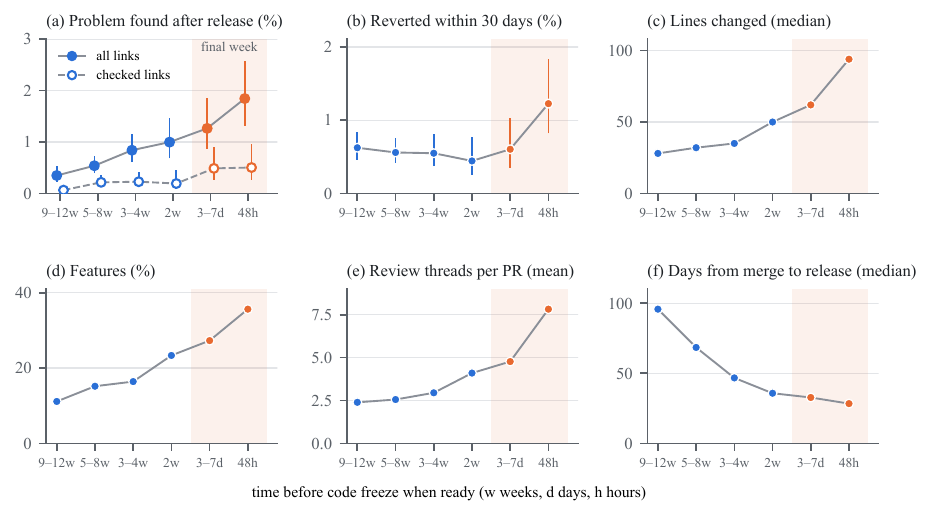}
\caption{How pull requests change as the freeze approaches, grouped by the time before code freeze at which they became ready (shaded: the final week). (a) Share with a problem found in the 90 days after release, for all links and for checked links. (b) Share reverted within 30 days of merge (checked links). (c--f) Lines changed, share of features, review threads, and days from merge to release. Bars are 95\% confidence intervals.}
\label{fig:changes}
\end{figure*}

\subsection{\textbf{Does late code fail more often, or are its failures found later? (RQ2)}}
\label{sec:rq2m}
Four common explanations could account for why late pull requests have more problems after release than early ones: the kinds of changes that land late~\cite{6341763,10.1145/3460319.3464819}, pressure on review~\cite{10.1145/2597073.2597076,8951283}, a crowded merge queue~\cite{10.1145/3302424.3303970}, and the freeze itself~\cite{k8sphases}.  

\textbf{What lands late (composition):} Larger changes are more likely to introduce defects~\cite{6341763,10.1145/3460319.3464819}.
If late changes differ from early ones in size or kind, the gap in problems may come from what lands late, not when it lands.
To test this, we reweight early pull requests from weeks 5 to 12 before the freeze, which come before the weekly number of pull requests starts to rise in week 4, to match late ones on size label (the size category Kubernetes assigns to each pull request), lines and files changed, kind labels, number of SIGs, milestone, priority, the author's prior pull requests, pull request age (the days from opening to readiness), and release. We use inverse-probability weights and a doubly robust estimator (Section~\ref{sec:causal}), with a bootstrap over releases, which resamples whole releases 400 times to estimate uncertainty.
 The share of the gap removed by reweighting is the share explained by composition.

\textbf{Pressure on review:} Developers under time pressure tend to cut back on quality assurance~\cite{KUUTILA2020106257}, and how a change is reviewed is linked to whether it introduces defects~\cite{10.1145/2597073.2597076,8951283}. Reviewers facing the deadline may therefore approve late pull requests with less scrutiny.
To test this, we compare late and early pull requests by the same author (author fixed effects, which compare each author only with themselves). We then estimate how much of the gap is explained by four review measures: review threads, reviews, whether \texttt{lgtm} was removed, and time from the last commit to readiness.

\textbf{A crowded merge queue (congestion):} When many changes merge at once, changes developed in parallel can conflict and break the build~\cite{10.1002/smr.2441}, even when each passes its tests alone~\cite{10.1145/3302424.3303970}.
A deadline packs merges into its final days, which may raise this risk.
To test this, we look within the final week and compare pull requests in the same 6-hour bin before the freeze.
We relate problems to the number of pull requests merged in the same area within 12 hours, total merges within 6 hours, and queue wait.
Congestion is supported only if the same relation also appears in weeks 2 to 12, when no deadline is near.

\textbf{The freeze itself (freeze response):} During the freeze, only changes for release-blocking issues may merge~\cite{k8sphases}.
A change that causes trouble may therefore be reverted to protect the release, even if it would otherwise get a later fix. Reverts also happen for reasons other than defects~\cite{7816476,10.1007/s10664-019-09688-8}, so more reverts need not mean more defects. Among pull requests with a problem within 30 days of merge, we test whether problems that surfaced during the freeze were more often reverted than fixed by a later pull request, after accounting for composition.

\textbf{Soak time:} Late code may also just have less time for its problems to be found before release. Every pull request in a release ships on the same day, so one merged closer to the freeze has less \textbf{soak time}, the time between merge and release. Kubernetes uses this time for testing and stabilization~\cite{k8scycle,k8sphases}, reliability engineering plans how much testing time each part of a system needs before release~\cite{5383374}, and release cycles are known to affect both how much testing happens before release~\cite{10.1007/s10664-014-9338-4} and how long finished work waits to reach users~\cite{10.1007/s10664-017-9548-7}. Because our main outcome counts problems only from the release onward, a late pull request could look worse even if it has no more problems than an early one.

To test this, we follow every pull request for the same 180 days from merge, regardless of when its release ships, and record whether its first problem was found before release or found after release. We keep pull requests whose 180 days had ended, which leaves out nearly all of v1.37. If late code is truly worse, late pull requests should have more problems in total. If its problems are only found later, the total should be the same, and more of them should fall after release. We apply the composition and author comparisons above to the total and to each part. We then compare how quickly problems are found after merge in late and early code, using the share found within each number of days. Finally, we predict the share of late pull requests' problems that soak time alone would place after release as $\hat{S} = \frac{1}{|L|}\sum_{i \in L} \frac{1}{m}\sum_{j=1}^{m} \mathbf{1}[d_j > s_i]$, where $L$ is the set of late pull requests with a problem, $s_i$ the soak time of $i$, and $d_1,\dots,d_m$ the discovery times (days from merge to first problem) of the $m$ early pull requests with a problem. We repeat this for each week before the freeze, each time using the discovery times of the other weeks.

\section{Results}

\subsection{\textbf{ How does the code-freeze rush unfold? (RQ1)}}

\textbf{The rush:} For most of the cycle, pull requests become ready at a steady pace, then surge just before the freeze. On an ordinary day in weeks 2 to 12 before the freeze, about 10 pull requests per release become ready. The pace picks up in the final week, and the last 48 hours alone bring about 70 pull requests per release (Fig.~\ref{fig:rush}(a)). The weekly dips are weekends (6\% of pull requests become ready on a weekend). The rush follows the deadline: in v1.31, when the freeze was moved two weeks later, the week before the original deadline brought only 48 pull requests, while the week before the new one brought 110, the most of any week in that release (Fig.~\ref{fig:rush}(b)).
The rush has also grown. Before v1.22, Kubernetes shipped four releases a year, and the final week brought 1.8 times as many pull requests as an average earlier week. Since the move to three releases a year, the final week has brought 2.5 times as many (Fig.~\ref{fig:rush}(c)). The ratio varies by release (1.2 to 3.5), and on average the share of late pull requests has risen by 5.2 percentage points (95\% CI: 2.5--8.0).

\textbf{The impact:} The closer to the freeze a pull request became ready, the more likely it was to have a problem found after release (Fig.~\ref{fig:changes}(a)).  The share increases steadily, from 0.35\% for pull requests ready 9 to 12 weeks before the freeze to 1.84\% for those ready in the final 48 hours. Checked links show the same rise at a lower level, from 0.06\% to 0.50\%. Overall, 1.5\% of late pull requests had a problem found after release, compared with 0.6\% of early ones. Late pull requests were therefore about 2.5 times as likely to have one (risk ratio 2.55 [1.93, 3.38]), and about 3 times as likely with checked links (2.93 [1.74, 4.95]). A placebo deadline six weeks before the freeze shows no such gap: pull requests ready just before this false deadline were no more likely to have a problem found after release (0.71 [0.38, 1.33]). After the move to three releases a year, the gap did not grow significantly with all links (+0.2 percentage points [$-0.6$, 0.9]), but it rose by 0.6 percentage points [0.2, 1.0] with checked links.
In v1.31, each deadline week had only one problem, too few to compare.

Reverts follow a different pattern (Fig.~\ref{fig:changes}(b)).
The share reverted within 30 days of merge stays between 0.4\% and 0.6\% until the final 48 hours, when it doubles to 1.2\%. Overall, late pull requests were more likely to be reverted within 30 days (1.57 [1.09, 2.26]), but not significantly more likely to be fixed (1.28 [0.98, 1.67]; checked links: 1.03 [0.54, 1.95]).

\textbf{What changes as the freeze nears:} Pull requests that become ready close to the freeze differ from earlier ones in what they change, but not in who writes them (Fig.~\ref{fig:changes}(c)--(f)).
From 9--12 weeks before the freeze to the final 48 hours, the median pull request more than triples in size, from 28 to 94 lines changed.
Features rise from 11\% to 36\% of pull requests, and review threads per pull request rise from 2.4 to 7.8.
Authors, however, are equally experienced in every group, with a median of 30 to 41 prior pull requests. In addition, the median time from merge to release falls from 96 days to 28 days. Late code is thus both different and less tested before release.

\subsection{\textbf{Does late code fail more often, or are its failures found later? (RQ2)}}
\label{sec:rq2res}

None of the four explanations accounts for more than a small part of the gap (Table~\ref{tab:explanations}).

\textbf{What lands late} explains about 1\% of the gap. Late pull requests are larger and more often labeled as features, but reweighting early pull requests to look like late ones leaves the gap almost unchanged (against weeks 5--12: 1.08 percentage points before and 1.07 after; checked links: 0.35 and 0.35).
Composition does, however, explain much of the higher revert rate of late pull requests: after reweighting, the 30-day revert gap halves and is no longer distinguishable from zero (+0.15 percentage points [$-0.31$, 0.48]).

\textbf{Pressure on review} does not explain the gap either. The gap remains when we compare late and early pull requests by the same author (+1.09 percentage points), and only about 5\% of it is explained by review. Late pull requests also receive more review.

\textbf{A crowded merge queue} is not supported. In the final week, problems are weakly related to the number of merges in the same area, but this relation does not appear in weeks 2 to 12, so it does not meet our test for congestion.

\textbf{The freeze itself} does not explain the gap. Problems that surface during the freeze are reverted about as often as problems found at other times, about one in five in both cases (adjusted difference +3.0 percentage points [$-6.6$, 12.6]).

\begin{table}[t]
\caption{Candidate explanations for the gap in problems found after release, with all links and with checked links (Section~\ref{sec:problems}). The gap: risk ratio. What lands late: share of the gap removed by reweighting. Other rows: percentage points (pp). IQR: interquartile range. 95\% confidence intervals in brackets.}
\label{tab:explanations}
\centering
\footnotesize
\setlength{\tabcolsep}{2.5pt}
\begin{tabularx}{\columnwidth}{@{}>{\raggedright\arraybackslash}Xllc@{}}
\toprule
Explanation (test) & All links & Checked links & Explains? \\
\midrule
\textbf{The gap:} late vs early & 2.55 [1.93, 3.38] & 2.93 [1.74, 4.95] & \\
\midrule
\textbf{What lands late} & 1.2\% [$-6.7$, 9.4] & 0.5\% [$-29.1$, 19.1] & No \\
\textbf{Pressure on review:} within author (pp) & 1.09 [0.63, 1.54] & 0.34 [0.10, 0.59] & \\
\textbf{Pressure on review:} review measures (pp) & 0.06 [0.02, 0.10] & 0.01 [$-0.02$, 0.03] & No \\
\textbf{Crowded queue:} same-area merges per IQR, final week (pp) & 0.66 [0.06, 1.25] & 0.40 [$-0.09$, 0.89] & \\
\textbf{Crowded queue:} same, weeks 2--12 (pp) & 0.03 [$-0.15$, 0.22] & 0.03 [$-0.09$, 0.16] & No \\
\textbf{Freeze response} & 3.0 [$-6.6$, 12.6] & 5.9 [$-7.6$, 19.4] & No \\
\bottomrule
\end{tabularx}
\end{table}

\textbf{Total vs timing:} Following checked links for 180 days after merge, 2.1\% of late and 1.5\% of early pull requests had a problem. 
Once the kind of changes that land late is taken into account, the difference is $-0.2$ percentage points [$-1.6$, 0.7]. We detect no difference in total, although the interval allows up to 0.7 percentage points more. 
The timing of those problems differs. Late pull requests had more problems found after release (0.47\% vs 0.18\%; adjusted +0.33 percentage points [0.17, 0.50]), and, after adjustment, slightly fewer found before release ($-0.5$ [$-2.0$, 0.6]). The pattern holds for the same author (after release +0.32 [0.09, 0.54]) and with all links (total +0.76 [$-0.49$, 1.82]; after release +1.15 [0.78, 1.50]).

\begin{figure*}[t]
\centering
\includegraphics[width=0.75\textwidth]{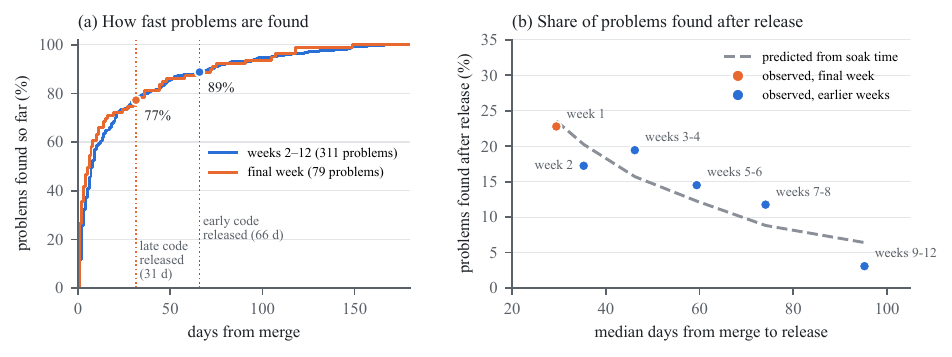}
\caption{Soak time. (a) Cumulative share of problems found after merge, late (final week) vs. early (weeks 2–12) PRs.  (b) Post-release share per week vs. median merge-to-release days.}
\label{fig:soak}
\end{figure*}

\textbf{Discovery speed:} Problems in late code surface as fast as problems in early code (Fig.~\ref{fig:soak}(a)). In both groups, 72\% of problems are found within 21 days of merge, and 87 to 88\% within 60 days.  In the first week, late code's problems are found slightly sooner (58\% vs 50\%, from 79 late problems). What differs is when the release comes. Late code ships a median of 31 days after merge, when 77\% of its problems have been found; early code ships after 66 days, when 89\% have been found.

 \textbf{Timing prediction:} Knowing only how long problems in early pull requests took to be found and how soon late code is released, we would expect 23.6\% of late pull requests' problems to be found after release; and the actual share was 22.8\%. For early pull requests, we would expect 11.4\% of their problems, and the actual share was 11.9\%.
The same holds in every week before the freeze, the share of problems found after release falls as time to release grows, from 23\% in the final week to 3\% in weeks 9 to 12, and stays within four percentage points of the prediction (Fig.~\ref{fig:soak}(b)). This also fits Fig.~\ref{fig:changes}(a) with all links: problems after release rise gradually from two to three months before the freeze, long before any rush, instead of a jump at the deadline. With checked links, it stays near 0.2\% until week 2 and rises to 0.5\% in the final week. Late code thus appears to be less tested before release, not worse.

\section{Discussion}

\textbf{Less tested, not worse:} Our results suggest that late code shows no detectable difference in problems in total, but more of its problems are found after release, because it has less time to be tested first. This echoes, for a single change, what Khomh et al. found for whole releases, where faster releases did not raise the number of post-release bugs users experienced~\cite{6224279}. It also agrees with work on how release cycles shape testing~\cite{10.1007/s10664-014-9338-4}, and with reliability engineering, which allocates testing time before release~\cite{5383374}.  Within a release, merging earlier and running longer before release coincide, and the v1.31 freeze shows that the rush follows the deadline. Release teams could lengthen the time between freeze and release, or give final-week merges extra soak time, as companies that deploy continuously do by running code internally before it reaches all users~\cite{savor2016continuous}. 

\textbf{Counting defects after release:} Many studies count defects in a window after release~\cite{4273265}, and others relate the timing of a change to its defects~\cite{sliwerski2005fridays,10.1145/1985441.1985464}. When the changes being compared reach the release at different times after they are made, a window that starts at the release mixes how often code fails with how soon its failures are noticed. In terms of Fig.~\ref{fig:dag}, our findings suggest that becoming ready late raises problems found after release mainly through the soak path. The shape of a time series can help tell these paths apart: deadline pressure predicts a jump at the deadline, while soak time predicts a gradual rise as the time to release shrinks. Studies that use post-release outcomes can also separate the two by following every change for the same window from its own start, and by reporting what was found before and after release.

\textbf{The shape of the rush:} Fixed release calendars are recommended because they make releases predictable~\cite{michlmayr2015and}. Our results add that they also make the rush predictable. Unlike the shorter cycles studied before~\cite{6224279,10.1007/s10664-014-9338-4}, Kubernetes moved to longer cycles, and the rush grew instead of spreading out. This is a single change in one project, so it does not show that longer cycles cause larger rushes. A predictable rush can be planned for, for instance, release teams can set review and test capacity for the final days.

\section{Threats to Validity}

\textbf{Construct validity:} Our counts are lower bounds: we count only problems linked back to a pull request. One author hand-coded the fix links, so the coding reflects one person's judgment; to limit bias, the coding page hid whether a pull request was late. A revert shows that a change was pulled out, not always that it was faulty. Readiness dates when a pull request was approved, not when its work was done. We describe the kind and area of a change by its labels, which do not always match the code: in Kubernetes, labels match the changed code fully in 46.6\% of pull requests~\cite{vaccargiu2026labels}. We measure soak time as the days from merge to release, a period the project defines as one of testing and stabilization~\cite{k8scycle,k8sphases}; we do not measure the testing itself.

\textbf{Internal validity:} Our estimates are causal only under the assumptions in Section~\ref{sec:causal}. The weighting and author comparisons adjust only for what we measured, so an unmeasured factor that makes a change both late and risky would bias them. Its E-value~\cite{vanderweele2017evalue} is 4.5 (3.3 for the lower confidence limit; checked links: 5.3 and 2.9): to explain away the gap, it would need a risk ratio this large with both being late and having a problem after release. Pull request age (opening to readiness) and milestone (read at collection time) may partly reflect the freeze, but reweighting changes the gap by only about 1\%. We added the soak time analysis and the descriptive series of the rush after seeing our planned results, so we report them as exploratory. The timing prediction assumes that late and early problems take equally long to notice; the nearly identical discovery curves (Fig.~\ref{fig:soak}(a)) support this assumption, but problems found after release may be noticed in other ways, for example by users.

\textbf{External validity:} We study one large project with automated testing and a strictly enforced freeze. Projects with fewer contributors, less automated testing, or a looser freeze may differ in the size of the rush and in how many problems are found before release.

\section{Conclusion and Future Work}
We found that a fixed release calendar makes the rush before a code freeze predictable. In Kubernetes, on each of the last 2 days before the freeze, 3 to 4 times as many pull requests become ready to merge as on an ordinary day, and code ready in the final week is more than twice as likely to have a problem found after release. Our results suggest that this gap comes mainly from timing, not from worse code, although a smaller difference in the code cannot be ruled out. Release teams can therefore target how long late code runs before release rather than when it merges. We see two directions for future work.

\textbf{Testing soak time directly:} Our evidence for soak time comes from timing within each release. A direct test needs releases whose time from freeze to release differs; across 27 Kubernetes releases, such a test was too weak to tell either way. We are extending our analysis to other projects with time-based releases and code freezes, to test whether longer soak time moves problems back before the release.

\textbf{Showing soak time to release teams:} We plan to build tooling that shows the rush as it builds and flags merged changes that will reach a release with little soak time, so that release teams can target extra testing where it is most needed, and to evaluate it with release team members through interviews.

\section{Data Availability}

Our code, data, hand-coded links and results are available online: \url{https://doi.org/10.6084/m9.figshare.34995733}.

\section*{Acknowledgment} \label{sec:ack}
The authors used Claude Code to assist with writing and initial analysis scripts; they reviewed all generated content and take full responsibility for the manuscript. This work has been partially supported by the Hector Stiftung.

\bibliographystyle{IEEEtran}
\bibliography{IEEEcontrol,references}

\end{document}